%% file: main.tex
\documentclass[11pt]{article}
\usepackage[preprint]{acl}
\usepackage{times}
\usepackage{latexsym}
\usepackage[T1]{fontenc}
\usepackage[utf8]{inputenc}
\usepackage{microtype}
\usepackage{inconsolata}
\usepackage{graphicx}
\usepackage{booktabs}
\usepackage{amsmath,amssymb}
\usepackage{xurl}
\usepackage{dblfloatfix}
\usepackage{placeins}
\newenvironment{papertable}{\begin{table*}[tb]}{\end{table*}}
\newenvironment{paperfigure}{\begin{figure*}[tb]}{\end{figure*}}
\newenvironment{columnfigure}{\begin{figure}[!t]}{\end{figure}}
\newenvironment{columntable}{\begin{table}[!htb]}{\end{table}}

\title{Diagnosing and Mitigating the Intonation Bottleneck\\
in Semantic Audio Tokens}
\author{
  \textbf{Akash Paswan, Abhishek Singh, Srinivasan Umesh} \\
  SPRING Lab, \\
  Indian Institute of Technology Madras \\
  \texttt{akashpaswan.iitkgp@gmail.com, SinghAbhishek1571@gmail.com, umeshs@ee.iitm.ac.in}
}

\begin{document}
\flushbottom
\clubpenalty=10000
\widowpenalty=10000
\displaywidowpenalty=10000
\maketitle
\begin{abstract}
The same words can express different focus or distinguish a statement from a question, yet these intonational contrasts can become much less accessible in semantic audio tokens. We investigate this bottleneck and introduce Hybrid Meaning Contrastive Semantic Tokenization (MCST), a controlled intervention at the semantic quantizer. A small adapter learns from triplets with the same word in which tune similarity conflicts with speaker similarity. Continuous and soft codeword contrastive losses, combined with framewise content preservation, improve native hard token representations while keeping the codec backbone, codebooks, and token rate fixed. Across five adapter runs, accuracy on five tune classes increases from 37.23\% to 66.85\% for Mimi and from 45.95\% to 66.04\% for SpeechTokenizer. Controlled pair separation reverses sign on both backbones, and matched ablations establish the roles of controlled pairing and quantization aware supervision. With the adapters frozen, independent downstream evaluation improves focus accuracy by 6.77 and 13.82 percentage points on unseen speakers and items. Sentence modality classification provides further transfer evidence for SpeechTokenizer. Reconstruction evaluation measures the preservation tradeoff and shows why sequential RVQ requires coherent residual recomputation. These results connect a diagnosed representation bottleneck to a targeted correction and independent evidence of prosodic utility.
\end{abstract}

\input{paper}

\section{Limitations}
Primary tune tests cover three English words. Downstream tasks test unseen speakers and texts. Multilingual speech, human listening, and spoken language understanding extend the frozen token classifiers studied here.

\section{Ethical Considerations}
\label{sec:ethics}
We use existing research corpora and collect no new recordings. IViE includes school-age speakers, and any redistribution must follow its data-use terms \citep{grabe2002ivie}. Potential risks are deceptive synthetic speech and misinterpretation of underrepresented speaking varieties. Deployment should include misuse safeguards and evaluation across speaker groups and varieties.

\bibliography{references}
\appendix
\input{appendix}
\end{document}

%% file: paper.tex
\section{Introduction}
\label{sec:intro}
Consider ``He is on the lilo.'' and ``He is on the lilo?'' The words are identical, but intonation changes a statement into a request for confirmation. Similarly, emphasizing \emph{blue} rather than \emph{car} changes what a speaker corrects in ``the blue car.'' Prosody, including pitch, prominence, timing, and grouping, helps listeners interpret these differences. Preserving the words alone can therefore leave an important part of the spoken message difficult to recover.

Neural audio codecs compress speech into discrete tokens that language models can process. Mimi, used in Moshi \citep{defossez2024moshi}, and SpeechTokenizer \citep{zhang2024speechtokenizer} assign a semantic role to the first codebook and use additional codebooks for acoustic reconstruction. This compact semantic stream offers an interface for spoken language modeling. To support decisions that depend on intonation, however, it must retain distinctions between utterances with the same words. Accurate word reconstruction alone cannot show whether those distinctions remain accessible.

\citet{vigneaux2026probing} show that nuclear tune information is distributed across Mimi's codebooks and call for learning tasks that better represent intonation. Their probes establish \emph{where} cues are accessible. They do not modify the codec to improve its hard semantic output. We address that intervention question: \emph{can the discrete semantic interface be corrected without retraining the backbone or expanding its token stream?} Our diagnosis identifies an accessibility gap between continuous and discrete representations on two codecs, along with a hard token geometry that often favors speaker matching over tune matching.

Our intervention, \emph{Hybrid Meaning Contrastive Semantic Tokenization} (Hybrid MCST), brings a controlled linguistic comparison directly into the codec's quantization process. Each triplet requires the positive, which has the same word and tune but a different speaker, to be closer to the anchor than the negative, which has the same word and speaker but a different tune. A soft codeword loss encourages this relation to survive the frozen codebook, while framewise consistency limits changes to the original semantic representation. Their joint action corrects the \emph{hard semantic output} through controlled comparisons, codebook aware learning, and content preservation. Training updates only a small residual adapter.

Across five runs, accuracy on five tune classes from hard semantic tokens rises by 29.62 points for Mimi and 20.09 for SpeechTokenizer. Controlled geometry reverses on both codecs, and matched ablations test the joint objective. Separate classifiers then use the frozen adapted tokens for focus and sentence modality on independent corpora with new speakers and texts. Thus the evidence connects a diagnosed bottleneck, a targeted correction, and prosodic utility beyond the adaptation labels.

We contribute a diagnosis of the hard semantic bottleneck on two codecs, an intervention that combines controlled contrasts with codebook aware learning and framewise preservation, and evidence from hard tokens, ablations, downstream transfer, and reconstruction.

\section{Related Work}
\label{sec:related}
\paragraph{Semantic audio codecs.}
SpeechTokenizer aligns its first residual vector quantization (RVQ) level with semantic teacher features and uses later levels for reconstruction \citep{zhang2024speechtokenizer}. Mimi combines semantic distillation with an independent acoustic branch \citep{defossez2024moshi}. Both expose the frozen semantic interface we adapt. \citet{liu2025inconsistency} reduce token variation under slicing and perturbation of the same audio. Our objective targets a complementary requirement: preserving differences between same word productions with different intonation, while reducing the influence of speaker differences. Robustness to nuisance variation must not erase the linguistic contrast.

\paragraph{Prosody in speech representations.}
\citet{sadok2025interpretability} analyze codec content, speaker identity, and pitch through post hoc attribute models. \citet{vigneaux2026probing} probe Mimi's nuclear tunes, grounded in human production and perception \citep{cole2023hierarchical}. Such analyses reveal cues in fixed representations, but do not test whether a frozen codec can be adapted so that the cues remain accessible in its native hard output. We intervene at that interface and evaluate the discrete output itself. Prosody also supports spoken question answering, although lexical cues can dominate \citep{chi2025prosody}. Our text matched focus test uses the English Prosody Dataset \citep{kachlicka2026english}, and our modality test uses IViE \citep{grabe2002ivie} to evaluate independent classifiers beyond the original tune labels.

\paragraph{Efficient adaptation and metric learning.}
CLAPSpeech learns text context/prosody correspondences through contrastive pretraining for text to speech \citep{ye2023clapspeech}. Our target is a codec's existing hard semantic output: controlled tune/speaker conflicts, frozen codebook supervision, and framewise preservation jointly correct its discrete geometry. Adapters \citep{houlsby2019parameter} and triplet losses \citep{schroff2015facenet} provide established building blocks. The distinctive intervention couples them to this quantization constraint. Generic and uncontrolled pairing controls test the linguistic construction, while continuous only MCST isolates codebook aware supervision. Independent frozen token transfer tests utility beyond fitting the contrastive task.

\section{Diagnosing the Semantic Bottleneck}
\label{sec:diagnosis}
We first ask where intonational distinctions are accessible before adaptation. A logistic regression probe classifies standardized vectors averaged over the annotated sentence final target word. For Mimi, we examine the encoder latent with 512 dimensions, selected codewords with 256 dimensions from each codebook, and the decoded quantized sum with 512 dimensions. Probes use codeword vectors. Integer token IDs have no meaningful numerical ordering. WavLM Base+ \citep{chen2022wavlm} provides a continuous speech representation reference.

\begin{columntable}
\centering
\input{tables/diagnosis}
\caption{Frozen representation diagnosis on held out Nuclear Tunes speakers: accuracy (\%, $\uparrow$). CB0 is Mimi's semantic stream. CB1 begins its acoustic branch. WavLM is a continuous reference.}
\label{tab:diagnosis}
\end{columntable}

The four tasks are five class tune classification, all eight nuclear tunes, falling versus rising edge tones (xLL/xHH), and high versus low pitch accent (Hxx/Lxx). H and L denote the tonal components. The five class partition follows the production/perception groupings of \citet{cole2023hierarchical}. Chance accuracy is 20\%, 12.5\%, 50\%, and 50\%, respectively. Table~\ref{tab:diagnosis} shows a pronounced five class gap between Mimi's encoder latent (73.68\%) and semantic CB0 (37.23\%). Acoustic CB1 reaches 47.66\%, illustrating that the nominal semantic stream is not where this contrast is most accessible. These probes establish accessibility to a specified linear classifier, not the absence of all recoverable information.

SpeechTokenizer's independent development stage diagnosis shows the same bottleneck: five class accuracy falls from 77.69\% before RVQ-1 to 40.04\% after it. These results motivate adapting the input to the semantic quantizer so that useful intonational distinctions survive its hard assignments. The final evaluations below use a common, fixed probe protocol for original and adapted representations.

Nearest codeword assignment offers an explanation for this bottleneck: many continuous vectors map to the same codeword. An intonational difference between vectors within that region is no longer distinguished by the token at that frame. Distillation focused on linguistic content need not separate productions of the same word with different tunes. We test this explanation through intervention, asking whether reshaping the quantizer input improves access to intonational distinctions after discretization.

\section{Hybrid MCST}
\label{sec:method}
\subsection{Controlled Contrastive Construction}
For each triplet $(A,P,N)$, all recordings contain the same target word. The positive $P$ has the anchor's exact eight class tune label but a different speaker and elicitation cue. The negative $N$ has the same speaker as $A$ but belongs to a different five class tune class. Thus speaker similarity favors the negative, while the intended intonational similarity favors the positive. Lexical identity cannot explain their ordering. We balance anchors across target words and five class classes and compare each anchor with all four other coarse classes. Within each requested negative class, we prefer smaller Hamming distance between the three tonal components, then balance recording reuse. These are controlled natural productions rather than synthetic pitch edits. Speaker identity is therefore a deliberate confound rather than an accidental shortcut.

\subsection{A Frozen Semantic Interface}
Our architecture shows the adaptation at Mimi's semantic interface. Let $z_t$ be a vector before the first semantic quantizer. We insert an identity initialized residual adapter:
\begin{equation}
\widetilde z_t=z_t+W_{\mathrm{up}}\,\mathrm{GELU}(W_{\mathrm{down}}z_t+b_d)+b_u.
\label{eq:adapter}
\end{equation}
The bottleneck has 64 units, and the up projection is initialized to zero. In Mimi, $z_t\in\mathbb R^{256}$ follows the frozen semantic input projection, yielding 33,088 trainable parameters. SpeechTokenizer uses its encoder output with 1,024 dimensions entering RVQ-1, yielding 132,160 parameters. The adapter is shared across all triplet members and applied framewise. No speaker, word, or tune label is needed at inference.

\begin{paperfigure}
\centering
\includegraphics[width=\textwidth]{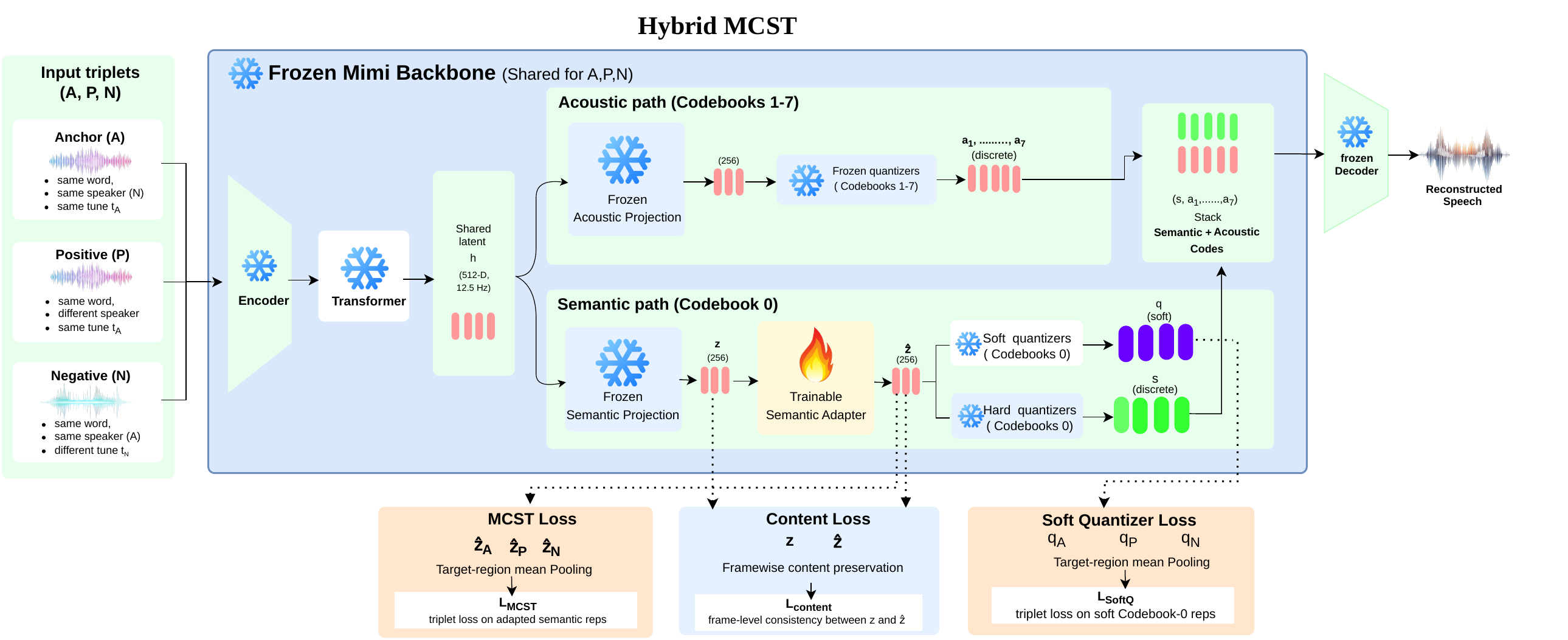}
\caption{Hybrid MCST at Mimi's semantic interface. Only the semantic adapter is trained. Adapted vectors and soft codeword vectors supply the contrastive losses. Original/adapted frames supply content preservation. Inference uses hard CB0, with acoustic CB1--7 unchanged. The soft path is training only.}
\label{fig:architecture}
\end{paperfigure}

\subsection{Continuous and Quantized Objectives}
For a representation sequence $v$, let $\mu(v)$ mean pool its annotated target frames, and let $d(u,v)=1-\cos(u,v)$. The continuous MCST loss is
\begin{align}
\ell(v_A,v_P,v_N)&=\big[m+d(\mu(v_A),\mu(v_P))\nonumber\\
&\qquad-d(\mu(v_A),\mu(v_N))\big]_+,\label{eq:triplet}\\
\mathcal L_{\mathrm{MCST}}&=\mathbb E_{(A,P,N)}\ell(\widetilde z_A,\widetilde z_P,\widetilde z_N),
\end{align}
with margin $m=0.2$. A continuous only objective may improve $\widetilde z$ while failing to induce useful hard assignments. We therefore add a contrast in the frozen quantizer's geometry. For codeword $e_k$, frozen internal projections $P_{\mathrm{in}},P_{\mathrm{out}}$, and temperature $\tau$,
\begin{align}
\pi_{tk}&=\frac{\exp[-D(P_{\mathrm{in}}\widetilde z_t,e_k)/\tau]}{\sum_j\exp[-D(P_{\mathrm{in}}\widetilde z_t,e_j)/\tau]},\\
q_t&=P_{\mathrm{out}}\left(\sum_k\pi_{tk}e_k\right),\\
\mathcal L_{\mathrm{softQ}}&=\mathbb E_{(A,P,N)}\ell(q_A,q_P,q_N).
\end{align}
$D$ matches each implementation's hard nearest neighbor rule: Euclidean distance for Mimi and squared Euclidean distance for SpeechTokenizer. Codewords and projections remain frozen. Gradients reach only the adapter. Temperature is audited using training frames, avoiding effectively one hot or uniform assignments (Appendix~\ref{app:training}).

Framewise content preservation penalizes movement away from the original semantic direction:
\begin{align}
\mathcal L_{\mathrm{content}}&=\frac{1}{|\mathcal V|}\sum_{t\in\mathcal V}\big[1-\cos(\widetilde z_t,\operatorname{sg}(z_t))\big],\\
\mathcal L&=\mathcal L_{\mathrm{MCST}}+0.25\mathcal L_{\mathrm{softQ}}+\mathcal L_{\mathrm{content}}.
\label{eq:total}
\end{align}
$\mathcal V$ contains valid target frames in the batch, and $\operatorname{sg}$ stops gradients. This constraint preserves framewise structure rather than only a pooled target average. It is a regularizer, not a guarantee of unchanged word identity. Reconstruction measurements test that consequence independently.

At inference (Figure~\ref{fig:architecture}), the hard quantizer selects semantic tokens from $\widetilde z$. Mimi's independent acoustic branch remains untouched. SpeechTokenizer's later RVQ levels encode residuals relative to RVQ-1. Replacing that first codeword while reusing its old residuals can create an inconsistent reconstruction. For coherent decoding, we fix the adapted RVQ-1 codeword and regenerate RVQ-2--8 with their frozen quantizers from the remaining original encoder residual. This changes their IDs, not their parameters or the training objective. Evaluations of semantic tokens use the same adapted RVQ-1 in either reconstruction mode.

\section{Experimental Setup}
\label{sec:setup}
\paragraph{Data and separation.}
We use all 3,661 natural Nuclear Tunes recordings from 29 speakers \citep{cole2023hierarchical}. The train/development/test split has 2,517/502/642 recordings from 20/4/5 disjoint speakers, and 5,700/1,020/1,440 controlled triplets. The sentence final words are \emph{harmony}, \emph{Madelyn}, and \emph{Melanie}. Tune evaluation is speaker disjoint. Independent downstream tasks test new words and sentences.

Mimi uses eight codebooks at 24\,kHz and 12.5 frames/s. SpeechTokenizer uses eight at 16\,kHz and 50 frames/s. Target intervals map to overlapping codec time bins, accounting for utterance crops and excluding padding. Appendix~\ref{app:data} specifies preprocessing and model versions.

\paragraph{Training and controls.}
All adapter conditions use five runs, AdamW with learning rate $10^{-3}$, batch size 64, and 20 epochs. Development loss selects checkpoints. A development only Mimi sweep of soft loss weights 0.25, 0.5, and 1 retained 0.25 to balance discrimination and representation movement (Appendix~\ref{app:training}). Bold rows identify full Hybrid MCST. Point differences subtract displayed scores.

Mimi controls share the frozen backbone, adapter, and update budget. They include supervised cross entropy over five tune classes, regression to the corpus's normalized $F_0$ trajectory, generic tune contrastive learning without lexical or speaker controls, and continuous only MCST. Temporary classification and regression heads are discarded at inference. A further Hybrid ablation removes controlled pairing while retaining both contrastive terms and content preservation, isolating the pairing contribution. The remaining ablations remove soft quantization supervision or training time content preservation.

\begin{paperfigure}
\centering
\includegraphics[width=\textwidth]{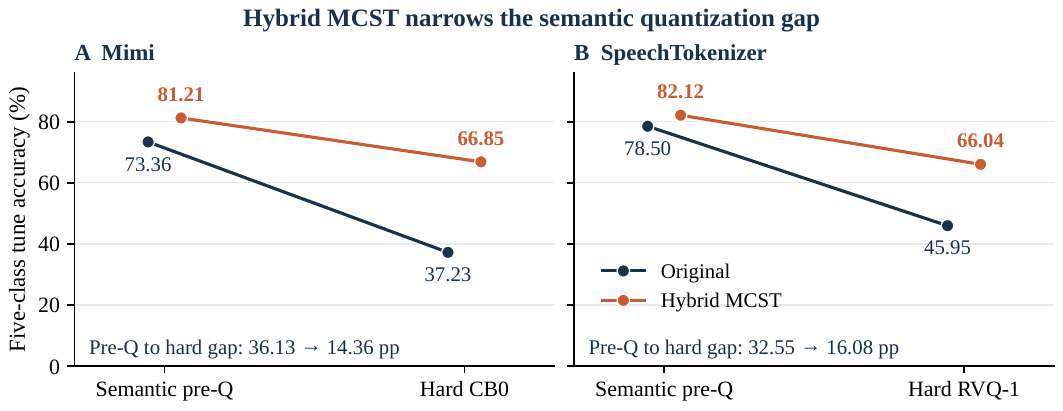}
\caption{The semantic quantization gap before and after Hybrid MCST on both codecs. Points show final test five class accuracy. Adapted scores average five runs. Connecting lines show the loss of linear accessibility between semantic prequantization and native hard codewords. The gap narrows in both backbones.}
\label{fig:localization}
\end{paperfigure}

\begin{papertable}
\centering
\input{tables/main_results}
\caption{Mimi final test results from hard semantic CB0. Tune accuracies and WER are percentages. UTMOS predicts naturalness. Adapted scores average five runs. Tune evaluation uses Nuclear Tunes. Reconstruction uses LibriSpeech test-clean.}
\label{tab:main}
\end{papertable}

\paragraph{Evaluation and uncertainty.}
Final nuclear probes standardize pooled representations and select logistic regression regularization by speaker grouped cross validation on training speakers before fitting on train plus development. We report accuracy in the main paper, with macro F1 and variability in Appendix~\ref{app:statistics}. Paired confidence intervals resample held out speakers and adapter runs. The initial localization diagnosis selects regularization on development accuracy. All final method comparisons share the same evaluation protocol.

For controlled geometry, separation is $d(A,N)-d(A,P)$ on pooled \emph{hard semantic codeword vectors}. Positive separation is the desired ordering. Triplet accuracy is the fraction with $d(A,P)<d(A,N)$. Reconstruction is evaluated on all 2,620 LibriSpeech test-clean utterances from 40 speakers \citep{panayotov2015librispeech}: word error rate (WER) with faster-whisper large-v3 \citep{radford2023whisper} and predicted naturalness with UTMOS \citep{saeki2022utmos}. These evaluations are independent of adapter training.

\section{Results and Analysis}
\label{sec:results}
\subsection{Gains Survive Hard Semantic Quantization}
Table~\ref{tab:main} reports all four nuclear tune tasks. Hybrid MCST gives Mimi the strongest tune accuracy among the content preserving methods, with a five class gain of 29.62 percentage points over pretrained (95\% CI: 22.39--36.83). Gains for the other three tasks also have intervals entirely above zero. Hybrid exceeds generic contrastive by 15.88 points and supervised FT by 19.31 points on five class classification. Because these controls share its adapter and training budget, extra capacity alone cannot explain the gain.

Pitch regression fits an acoustic trajectory without requiring cross speaker tune agreement in the token space. Supervised classification can improve its temporary head without equally improving the frozen codebook. Controlled contrast instead separates same word tune differences despite speaker similarity. Hybrid's quantized term makes that relation relevant to the token interface.

\begin{papertable}
\centering
\input{tables/backbones}
\caption{SpeechTokenizer final test results from hard RVQ-1. Hybrid reconstruction uses coherent residual recomputation. Mimi results appear in Table~\ref{tab:main}. Codec rates and topologies differ, so comparisons are within each backbone.}
\label{tab:backbones}
\end{papertable}

\subsection{Why the Gain Survives Quantization}
Figure~\ref{fig:localization} compares semantic representations before and after native hard quantization. For Mimi, prequantization accuracy increases from 73.36\% to 81.21\%, while hard CB0 rises from 37.23\% to 66.85\%. The gap narrows from 36.13 to 14.36 points. Continuous only MCST reaches 53.40\% hard token accuracy. Adding the quantization aware term improves it by 13.45 points. SpeechTokenizer shows the same pattern of a larger gain after hard quantization, supporting the intervention across both interfaces.

The soft quantization loss evaluates weighted frozen codewords, encouraging adapter movement that affects codebook assignments rather than continuous separation alone. The larger hard token improvement and soft loss ablation support this account. Native hard token evaluation verifies the resulting correction, since the soft surrogate alone does not guarantee improved discrete assignments.

\subsection{The Effect Extends to a Second Codec}
Table~\ref{tab:backbones} shows that the effect extends to sequential RVQ: SpeechTokenizer improves from 45.95\% to 66.04\% on five class tunes and from 26.32\% to 44.74\% on eight class tunes. Edge and accent accuracy rise by 8.03 and 24.76 points. Both codecs expose a continuous input to a frozen first semantic quantizer. That shared interface is what the objective adapts. Matching each codec's native distance rule allows the same design to improve hard token intonational accessibility despite different frame rates and residual topologies. The reconstruction consequences, however, depend on the topology, as discussed below.

\subsection{Controlled Geometry Reverses}
\begin{columnfigure}
\centering
\includegraphics[width=\columnwidth]{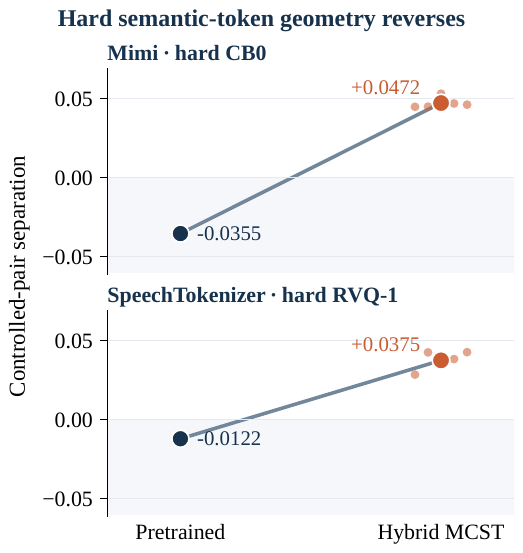}
\caption{Controlled geometry on 1,440 held out triplets per backbone. Separation above zero favors the same tune positive. Large points show original and mean Hybrid values. Small points show the five adapted runs.}
\label{fig:geometry}
\end{columnfigure}
Figure~\ref{fig:geometry} directly tests whether the hard output meets the learning objective. Mimi's mean separation changes from $-0.0355$ to $+0.0472$. For SpeechTokenizer, it changes from $-0.0122$ to $+0.0375$. The mean ordering now favors tune agreement across speakers over speaker agreement across tunes. Triplet accuracy rises from 33.68\% to 64.32\% for Mimi and from 32.22\% to 59.46\% for SpeechTokenizer. Separation measures the average distance margin, while triplet accuracy counts correctly ordered examples. Both improve, so the change is visible across many comparisons. Because the word is identical in all three recordings and speaker identity favors the negative, lexical or speaker matching cannot satisfy the desired ordering.

The geometry flip therefore tests the intended contrast more directly than classification accuracy alone. It does not imply full speaker invariance. It shows that tune similarity becomes more influential for these held out comparisons.

\begin{papertable}
\centering
\input{tables/ablations}
\caption{Mimi component ablations, averaged over five runs. ``Changed'' is the percentage of target frames with different CB0 IDs. $H$ is token entropy. Content preservation balances tune discrimination and reconstruction.}
\label{tab:ablations}
\end{papertable}

\subsection{Reconstruction Depends on Codec Topology}
For Mimi, WER changes from 3.715\% to 3.783\%, an increase of 0.068 percentage points with a paired 95\% interval of $[-0.015,0.156]$. UTMOS changes from 3.630 to 3.595, a decrease of 0.035 ($[-0.051,-0.022]$). The reconstruction cost is small at this operating point, although predicted naturalness is measurably lower. We therefore describe a favorable observed tradeoff, not exact preservation.

SpeechTokenizer requires a topology aware inference step. Its later codewords approximate the encoder residual left after RVQ-1. If RVQ-1 changes but the old residual codewords are retained, they still compensate for the \emph{original} first codeword, making their sum inconsistent with the new one. Recomputing the residual stages realigns that compensation without retraining the codec. Mimi does not have this dependency: its acoustic branch is quantized independently and remains unchanged.

The inference comparison supports this explanation. Reusing original RVQ-2--8 IDs after changing RVQ-1 gives 3.834\% WER and 3.228 UTMOS. Coherent residual recomputation yields 3.240\% and 3.659, recovering much of the reconstruction penalty. The original codec remains at 3.138\% and 3.901. The same adapted semantic tokens therefore admit substantially better reconstruction when their residuals are coherent. Full paired estimates appear in Appendix~\ref{app:reconstruction}.

\subsection{How the Three Constraints Work Together}
Table~\ref{tab:ablations} separates the roles of the constraints. Without the soft quantization term, five class accuracy falls to 53.40\%: continuous separation alone transfers less effectively through the hard codebook. Removing pairing controls reduces it to 60.34\%, with especially large losses in accent classification (80.19\% to 71.06\%). Uncontrolled attraction need not resolve cases where speaker similarity conflicts with tune similarity. The controlled construction makes that conflict part of the learning signal.

Removing content preservation pushes accuracy on five tune classes to 79.00\%, but changes 87.02\% of semantic frames, lowers entropy to 4.424 bits, and increases WER to 4.494\%. Full Hybrid changes 32.62\% of frames, with entropy of 5.569 bits and WER of 3.783\%. A pooled triplet objective can satisfy the tune relation while discarding distinctions within each target. Framewise consistency penalizes such movement at individual frames. The joint changes in token usage and WER support its role in keeping the correction compatible with the frozen codec, rather than maximizing tune discrimination alone.

\section{Downstream Prosodic Tasks}
\label{sec:downstream}
Independent downstream tasks test the correction's utility. We freeze the adapters trained on nuclear tunes and evaluate focus and statement/question classification on two separate corpora, neither used for adapter training or selection. These tasks introduce new labels, speakers, and texts. Within each contrast, the words are identical, so successful classification requires cues from their spoken realization.

\paragraph{A common frozen token classifier.}
We average hard CB0/RVQ-1 codeword vectors into 12 ordered time bins to retain where prominence occurs. A classifier with one hidden layer of 64 units learns the downstream labels from these vectors. It receives neither transcripts nor acoustic codebooks. All conditions share the classifier architecture, folds, and settings within each backbone. Results average three classifier runs and five adapter runs where applicable. Development loss selects checkpoints.

\paragraph{What the metrics measure.}
\emph{Clip accuracy} is the percentage of recordings classified correctly. \emph{Pair accuracy} compares recordings with the same speaker and words: the late focus version should receive a higher late focus probability, and the question should receive a higher question probability. Ties receive half credit. For example, ``read \textsc{books}'' should rank above ``\textsc{read} books'' for late focus. Both metrics have 50\% chance performance. IViE scores weight regional varieties equally.

\paragraph{Contrastive focus.}
The label identifies whether the first or second word carries focus: ``\textsc{read} books'' corrects the action, whereas ``read \textsc{books}'' corrects the object. The English Prosody Dataset supplies 564 natural clips from six speakers, with 47 early/late focus item pairs per speaker \citep{kachlicka2026english}. Thirty test folds hold out both a speaker and an item group, so a model cannot solve the test by memorizing a training speaker or phrase. Each clip is tested once.

\begin{columntable}
\centering
\input{tables/downstream}
\caption{Downstream accuracy (\%) from frozen hard semantic tokens. Focus tests unseen speakers and items. Modality tests unseen speakers, sentences, and regional varieties. ``Pair'' measures ranking within a speaker/text matched pair. Chance is 50\% for both metrics.}
\label{tab:downstream}
\end{columntable}

Table~\ref{tab:downstream} shows Mimi improving from 69.39\% to 76.16\% clip accuracy and SpeechTokenizer from 73.82\% to 87.64\%: gains of 6.77 and 13.82 percentage points, with positive paired intervals. Their pair accuracies rise to 91.06\% and 96.95\%. Mimi Hybrid exceeds generic contrastive by 2.54 clip and 1.51 pair points, also with positive paired intervals.

Focus and nuclear tunes have different labels but share pitch and prominence cues. Requiring same word tune differences to survive quantization can make focus cues more accessible. Ordered bins retain their location. Classifier design and training settings are matched across conditions. The adapter sees no focus labels or downstream development data: this gain tests transfer of the corrected tokens, rather than additional codec training on the new task. Improvement over generic contrastive further supports the controlled intervention.

\paragraph{Sentence modality.}
Here the model decides whether ``He is on the lilo'' supplies information or asks for confirmation. The words and word order are identical. The intended modality is conveyed through intonation. We use 332 IViE clips from 83 speakers across seven regional varieties \citep{grabe2002ivie}, comprising this contrast and ``You remembered the lillies''. Fourteen test folds hold out both a regional variety and the other sentence. For example, a model trained on the \emph{lilo} contrast in five varieties is tested on the \emph{lillies} contrast in an unseen variety. This simultaneously tests new speakers, text, and regional intonation patterns.

SpeechTokenizer improves from 53.01\% to 58.67\% clip accuracy and from 59.45\% to 72.16\% pair accuracy, with positive paired 95\% intervals. Mimi improves to 56.44\% and 66.62\%, although its original to Hybrid intervals include zero. In this text matched task, improved separation of intonational patterns can help distinguish the speaker's communicative choice without a transcript shortcut. Testing both a new sentence and a new regional variety asks more than the nuclear tune probe. The particularly large SpeechTokenizer pair gain shows improved discrimination within those held out contrasts. Focus supplies the strongest transfer evidence across both backbones, while modality adds evidence particularly for SpeechTokenizer. Appendix~\ref{app:downstream} gives paired intervals and classifier settings.

\FloatBarrier
\section{Conclusion}
Hybrid MCST corrects a frozen codec's semantic interface through controlled intonational contrasts, codebook aware learning, and framewise preservation. Reversed hard token geometry and independent downstream transfer connect this intervention to prosodic utility beyond the training labels. Ablations establish the contributions of its constraints, while reconstruction tests identify the role of codec topology. This correction uses a small adapter with the original vocabulary, token rate, and backbone.

%% file: tables/diagnosis.tex
\begingroup\small
\renewcommand{\arraystretch}{1.12}
\setlength{\tabcolsep}{1.5pt}
\begin{tabular}{lrrrr}
\toprule
Representation & 5-way & 8-way & Edge & Accent \\
\midrule
WavLM Base+ & 85.20 & 62.77 & 98.73 & 91.90 \\
Encoder latent & 73.68 & 47.98 & 97.45 & 81.78 \\
CB0 (semantic) & 37.23 & 19.63 & 70.38 & 51.40 \\
CB1 (acoustic) & 47.66 & 29.75 & 79.94 & 65.11 \\
CB2 (acoustic) & 34.42 & 26.17 & 73.25 & 58.72 \\
Full quantized & 45.48 & 29.28 & 76.11 & 65.11 \\
\bottomrule
\end{tabular}
\endgroup

%% file: tables/main_results.tex
\begingroup\small
\renewcommand{\arraystretch}{1.12}
\setlength{\tabcolsep}{4pt}
\begin{tabular}{lrrrrrr}
\toprule
Method & 5-way & 8-way & Edge & Accent & WER$\downarrow$ & UTMOS$\uparrow$ \\
\midrule
Pretrained & 37.23 & 19.31 & 74.20 & 54.52 & 3.715 & 3.630 \\
Supervised FT & 47.54 & 28.69 & 81.66 & 63.08 & 3.709 & 3.627 \\
F$_0$ regression & 37.04 & 20.19 & 73.31 & 54.98 & 3.721 & 3.630 \\
Generic contrastive & 50.97 & 27.60 & 83.57 & 64.95 & 3.700 & 3.626 \\
Continuous MCST & 53.40 & 33.18 & 87.39 & 64.49 & 3.712 & 3.621 \\
\textbf{Hybrid MCST} & \textbf{66.85} & \textbf{43.30} & \textbf{94.08} & \textbf{80.19} & \textbf{3.783} & \textbf{3.595} \\
\bottomrule
\end{tabular}
\endgroup

%% file: tables/backbones.tex
\begingroup\small
\renewcommand{\arraystretch}{1.12}
\setlength{\tabcolsep}{4pt}
\begin{tabular}{lrrrrrr}
\toprule
SpeechTokenizer & 5-way & 8-way & Edge & Accent & WER$\downarrow$ & UTMOS$\uparrow$ \\
\midrule
Original & 45.95 & 26.32 & 81.21 & 59.66 & 3.138 & 3.901 \\
\textbf{Hybrid MCST} & \textbf{66.04} & \textbf{44.74} & \textbf{89.24} & \textbf{84.42} & \textbf{3.240} & \textbf{3.659} \\
\bottomrule
\end{tabular}
\endgroup

%% file: tables/ablations.tex
\begingroup\small
\renewcommand{\arraystretch}{1.12}
\setlength{\tabcolsep}{4pt}
\begin{tabular}{lrrrrrrr}
\toprule
Mimi variant & 5-way & 8-way & Edge & Accent & WER$\downarrow$ & Changed & $H$ (bits) \\
\midrule
\textbf{Hybrid MCST} & \textbf{66.85} & \textbf{43.30} & \textbf{94.08} & \textbf{80.19} & \textbf{3.783} & \textbf{32.62} & \textbf{5.569} \\
$-$ soft-quantization loss & 53.40 & 33.18 & 87.39 & 64.49 & 3.712 & 17.30 & 5.662 \\
$-$ content preservation & 79.00 & 54.33 & 98.34 & 86.95 & 4.494 & 87.02 & 4.424 \\
$-$ controlled pairing & 60.34 & 37.63 & 91.85 & 71.06 & 3.734 & 28.96 & 5.852 \\
\bottomrule
\end{tabular}
\endgroup

%% file: tables/downstream.tex
\begingroup\small
\renewcommand{\arraystretch}{1.12}
\setlength{\tabcolsep}{1.5pt}
\begin{tabular}{lrrrr}
\toprule
Frozen semantic tokens & \shortstack{Focus\\Clip} & \shortstack{Focus\\Pair} & \shortstack{Modality\\Clip} & \shortstack{Modality\\Pair} \\
\midrule
\shortstack[l]{Mimi\\Original} & 69.39 & 84.87 & 53.91 & 61.45 \\
\shortstack[l]{Mimi\\Generic contrastive} & 73.62 & 89.55 & 53.41 & 62.00 \\
\textbf{\shortstack[l]{Mimi\\Hybrid MCST}} & \textbf{76.16} & \textbf{91.06} & \textbf{56.44} & \textbf{66.62} \\
\midrule
\shortstack[l]{SpeechTokenizer\\Original} & 73.82 & 91.49 & 53.01 & 59.45 \\
\textbf{\shortstack[l]{SpeechTokenizer\\Hybrid MCST}} & \textbf{87.64} & \textbf{96.95} & \textbf{58.67} & \textbf{72.16} \\
\bottomrule
\end{tabular}
\endgroup

%% file: appendix.tex
\section{Data and Implementation Details}
\label{app:data}
\paragraph{Nuclear Tunes.}
We use the available natural recordings and forced-aligned TextGrids from the public release\footnote{\url{https://osf.io/zgvnp/}}. All 3,661 recordings pass waveform, word-order, target-boundary, and target-energy checks. Feature extraction encodes the full waveform and then selects the annotated sentence-final target. The five-way partition is \{HHH,HHL\}, \{HLL,HLH\}, \{LHH\}, \{LLH,LHL\}, \{LLL\}. Edge classification retains xLL and xHH only (314 test recordings); full-tune and accent tasks use all 642 test recordings.

Training contains 1,425 balanced anchors, 95 in each word/class cell, with four negatives from different coarse classes per anchor. Positives differ in speaker and elicitation cue; negatives match speaker and word. Triplet members remain within their speaker-disjoint split. The three target words recur across splits; primary nuclear-tune results measure speaker generalization, while downstream experiments separately test unseen texts.

\paragraph{Frames and pretrained codecs.}
At frame rate $r$, target bounds $[a,b)$ map to $[\lfloor ar\rfloor,\lceil br\rceil)$, clipped to valid frames. Padding is excluded from pooling and losses. Mimi uses the official Moshi tokenizer from the \texttt{kyutai/moshiko-pytorch-bf16} release, with eight active codebooks and independent semantic/acoustic branches. Its shared latent is 512-dimensional and raw codewords are 256-dimensional. SpeechTokenizer uses the official HuBERT-average checkpoint, with eight sequential RVQ levels and 1,024-dimensional semantic vectors. Both models, their codeword tables, and quantizer buffers remain frozen. Extraction checks saved IDs against decoded codeword vectors; Mimi additionally verifies unchanged acoustic IDs after adaptation. Exact implementation and checkpoint identifiers are retained in the experiment provenance records.

\paragraph{Software.}
Neural computation uses PyTorch 2.7.1 with CUDA 12.6 and torchaudio 2.7.1. Mimi uses Moshi 0.2.13, and SpeechTokenizer uses the official 1.0.0 implementation. WavLM extraction uses Transformers 4.57.6, and linear probes use scikit-learn 1.7.2. Reconstruction evaluation uses faster-whisper 1.2.1 with CTranslate2 4.8.2 and SpeechMOS 1.2.0 with the \texttt{utmos22\_strong} predictor. Appendix~\ref{app:reconstruction} reports the decoding and scoring parameters.

\paragraph{Downstream subsets.}
Focus uses natural target clips from the English Prosody Dataset\footnote{\url{https://osf.io/pkrh8/}}, excluding synthetic morphs and carrier sentences. IViE uses complete statement/question pairs for two texts in Belfast, Bradford, Cambridge, Dublin, Leeds, London, and Newcastle. One speaker missing a required recording is excluded before evaluation. The 332-clip subset is a controlled selection from the larger corpus. LibriSpeech test-clean contains 2,620 utterances from 40 speakers, under the source's CC BY 4.0 license.

\section{Training and Weight Selection}
\label{app:training}
The identity-initialized adapters use biased 256--64--256 layers for Mimi and 1,024--64--1,024 for SpeechTokenizer, with GELU. AdamW uses learning rate $10^{-3}$, zero weight decay, batch size 64, and gradient clipping at norm 5. There is no learning-rate scheduler. Each of 20 epochs has 89 complete updates; four of the shuffled 5,700 triplets are dropped per epoch. Checkpoints minimize total development loss, breaking ties by content loss, contrastive loss, then earlier epoch. Content loss is disabled in both training and selection for the no-content ablation.

\paragraph{Computational resources.}
GPU inference runs on NVIDIA RTX A6000 cards with 48\,GB memory. Feature extraction uses one GPU, while reconstruction and metric evaluation use as many as eight GPUs through deterministic utterance sharding. Adapter optimization uses cached representations on CPU. Saved adapter-training logs account for 5.77 aggregate CPU-hours across final systems, baselines, ablations, and weight-selection pilots. The five final Hybrid runs require 1.51 aggregate CPU-hours for Mimi and 0.07 for SpeechTokenizer. The frozen checkpoints contain 96.15M parameters for Mimi, 120.46M for SpeechTokenizer, 94.38M for WavLM Base+, approximately 1.55B for Whisper large-v3, and 102.77M for UTMOS. Only the 33,088-parameter Mimi adapter or the 132,160-parameter SpeechTokenizer adapter is optimized. GPU evaluation jobs were not instrumented with reliable aggregate runtime, so we report their hardware, parallelism, corpus coverage, and model sizes rather than reconstructing GPU-hours retrospectively.

Mimi's soft temperature is 0.5 with Euclidean distance; SpeechTokenizer's is 2,000 with squared Euclidean distance. Temperatures reflect their different native distance scales. A training-frame audit chooses assignments between the one-hot and uniform regimes and verifies that soft top-1 matches the native hard quantizer. The contrastive margin is 0.2; continuous and content terms have weight 1.

\begin{columntable}
\centering\input{tables/dev_pilots}
\caption{Development-only Mimi soft-loss weight comparison, using one run. Scores are hard-CB0 accuracy (\%). ``Changed'' measures target-token changes; ``Movement'' is framewise cosine loss.}
\label{tab:pilots}
\end{columntable}
Table~\ref{tab:pilots} reports all three candidate Hybrid weights. Increasing the soft-loss weight improves tune discrimination but increases token and representation movement. We select 0.25 as the lower-movement operating point before the five-run evaluation. This comparison uses development data and is separate from final-test results.

\section{Supporting Nuclear-Tune Evidence}
\label{app:diagnosis}
\begin{columntable}
\centering\input{tables/nuclear_summary}
\caption{Hybrid's final hard-semantic scores (\%, mean $\pm$ run SD). The last column gives paired 95\% intervals for the accuracy gain over original, in percentage points. ST denotes SpeechTokenizer.}
\label{tab:nuclear-summary}
\end{columntable}
The original Mimi diagnosis selects probe regularization on development accuracy and refits on train plus development. Uncertainty is estimated by bootstrapping held-out speakers. WavLM's layer is selected on development data: layer 7 for five/eight-way tunes and accent, layer 5 for edge. Table~\ref{tab:all-codebooks} adds acoustic codebooks CB3--7 to the representations in Table~\ref{tab:diagnosis}, completing the diagnosis without repeating its rows. Figure~\ref{fig:localization} uses the final evaluation protocol for both codecs, allowing a matched comparison before and after hard semantic quantization.

\begin{columntable}
\centering\input{tables/diagnosis_all_accuracy}
\caption{Additional frozen Mimi acoustic codebooks: accuracy (\%). The encoder latent, CB0--2, and full quantized sum appear in Table~\ref{tab:diagnosis}.}
\label{tab:all-codebooks}
\end{columntable}

SpeechTokenizer's initial diagnosis fits probes using training speakers and evaluates development speakers, without accessing the test split. Its prequantization-minus-hard gaps are 37.65 points for five-way, 27.49 for eight-way, 26.75 for edge, and 25.70 for accent. Final method comparisons select regularization by speaker-grouped training cross-validation and evaluate the held-out test speakers; the initial development values are not interchangeable with final-test estimates.

\label{app:statistics}
Table~\ref{tab:nuclear-summary} combines accuracy, macro-F1, run variability, and paired gain intervals for the two final Hybrid backbones. Standard deviation describes optimization variability; the gain intervals additionally resample held-out speakers. Original codecs are deterministic baselines, rather than five separately trained models. Confidence intervals use 10,000 paired draws; they describe individual comparisons without a multiple-testing adjustment.

\section{Reconstruction and Coherent Residuals}
\label{app:reconstruction}
WER divides corpus edit count by reference word count, after applying the same lowercase, punctuation-removal, and whitespace normalization to both reference and hypothesis. The fixed recognizer is faster-whisper large-v3, with English transcription, beam size 5, temperature zero, VAD disabled, and no previous-text conditioning. Reconstructed audio is aligned to source length. UTMOS uses the SpeechMOS implementation and its strong VoiceMOS 2022 predictor on mono 16\,kHz audio. It measures predicted naturalness, rather than human opinion scores.

For SpeechTokenizer, let $h$ be the original encoder sequence and $\widehat q_1$ the codeword selected from its adapted semantic sequence. Coherent inference initializes $r_1=h-\widehat q_1$. For each later frozen quantizer, it selects $q_k$ from $r_{k-1}$ and updates $r_k=r_{k-1}-q_k$. The decoder receives $\widehat q_1+\sum_{k=2}^8q_k$. An audit verifies that forcing original RVQ-1 through this cascade reproduces all original IDs, while the adapted cascade retains the chosen RVQ-1 exactly.

\begin{columntable}
\centering\input{tables/st_reconstruction}
\caption{SpeechTokenizer inference ablation with fixed trained adapters. Recomputing residuals improves reconstruction while retaining the same adapted RVQ-1 semantic tokens.}
\label{tab:coherent}
\end{columntable}
Table~\ref{tab:coherent} isolates the inference rule. Coherent-minus-stale differences are $-0.594$ WER points (95\% CI: $[-0.802,-0.401]$) and $+0.431$ UTMOS ($[0.383,0.480]$). Relative to the original codec, coherent reconstruction has a $+0.102$-point WER difference and $-0.242$ UTMOS difference. For Mimi, corresponding differences are $+0.068$ WER points ($[-0.015,0.156]$) and $-0.035$ UTMOS ($[-0.051,-0.022]$). Point differences throughout the paper subtract the displayed scores; confidence intervals and standard deviations use the original measurements. Paired intervals resample adapter runs and LibriSpeech speakers.

\section{Downstream Classifier and Uncertainty}
\label{app:downstream}
The 12-bin classifier uses a 64-unit GELU layer and dropout 0.2. AdamW uses learning rate $3\times10^{-4}$, weight decay $10^{-3}$, batch size 32, at most 80 epochs, and patience 8. Three runs select checkpoints by development cross-entropy. Settings are identical across conditions within a backbone.

Focus reserves a second speaker and item group for development; four speakers and three groups supply training. IViE reserves a second variety for development and five for training. Both IViE sentence directions are tested. Each clip receives one test prediction per run.

Table~\ref{tab:downstream-ci} resamples focus speakers, or IViE varieties and their speakers, after averaging model runs. The generic control was added after the original downstream experiments with the same fixed protocol. Adapter checkpoints remain fixed throughout downstream evaluation.

\begin{columntable}
\centering\input{tables/downstream_uncertainty}
\caption{Hybrid-minus-reference downstream gains (percentage points), with paired 95\% intervals. Both clip and pair metrics are retained for every listed comparison. ST denotes SpeechTokenizer.}
\label{tab:downstream-ci}
\end{columntable}

%% file: tables/dev_pilots.tex
\begingroup\small
\renewcommand{\arraystretch}{1.12}
\setlength{\tabcolsep}{1.5pt}
\begin{tabular}{lrrrrrr}
\toprule
$\lambda_Q$ & 5-way & 8-way & Edge & Accent & Changed & Movement \\
\midrule
0.25 & 64.74 & 38.25 & 94.65 & 76.10 & 30.56 & 0.0535 \\
0.50 & 70.52 & 47.01 & 94.65 & 83.27 & 40.00 & 0.0667 \\
1.00 & 73.51 & 50.40 & 95.06 & 86.65 & 47.35 & 0.0826 \\
\bottomrule
\end{tabular}
\endgroup

%% file: tables/nuclear_summary.tex
\begingroup\small
\renewcommand{\arraystretch}{1.12}
\setlength{\tabcolsep}{1.5pt}
\begin{tabular}{lrrr}
\toprule
Codec / task & Accuracy & Macro-F1 & Gain 95\% CI \\
\midrule
Mimi / 5-way & 66.85 $\pm$ 0.85 & 63.12 $\pm$ 0.78 & [22.39, 36.83] \\
Mimi / 8-way & 43.30 $\pm$ 0.61 & 42.17 $\pm$ 0.79 & [16.59, 31.14] \\
Mimi / Edge & 94.08 $\pm$ 0.77 & 94.03 $\pm$ 0.77 & [11.97, 26.81] \\
Mimi / Accent & 80.19 $\pm$ 0.67 & 80.15 $\pm$ 0.68 & [18.36, 32.71] \\
ST / 5-way & 66.04 $\pm$ 1.78 & 62.99 $\pm$ 2.21 & [13.07, 28.14] \\
ST / 8-way & 44.74 $\pm$ 2.52 & 44.27 $\pm$ 2.58 & [13.06, 23.53] \\
ST / Edge & 89.24 $\pm$ 0.91 & 89.13 $\pm$ 0.93 & [0.40, 15.42] \\
ST / Accent & 84.42 $\pm$ 1.31 & 84.37 $\pm$ 1.30 & [17.25, 33.11] \\
\bottomrule
\end{tabular}
\endgroup

%% file: tables/diagnosis_all_accuracy.tex
\begingroup\small
\renewcommand{\arraystretch}{1.12}
\setlength{\tabcolsep}{4pt}
\begin{tabular}{lrrrr}
\toprule
Mimi acoustic codebook & 5-way & 8-way & Edge & Accent \\
\midrule
CB3 & 34.27 & 17.76 & 60.19 & 56.54 \\
CB4 & 34.11 & 18.54 & 62.42 & 57.48 \\
CB5 & 26.48 & 12.62 & 53.82 & 52.02 \\
CB6 & 28.35 & 16.67 & 54.78 & 55.45 \\
CB7 & 27.57 & 16.51 & 59.87 & 54.67 \\
\bottomrule
\end{tabular}
\endgroup

%% file: tables/st_reconstruction.tex
\begingroup\small
\renewcommand{\arraystretch}{1.12}
\setlength{\tabcolsep}{4pt}
\begin{tabular}{lrr}
\toprule
SpeechTokenizer inference & WER (\%) & UTMOS \\
\midrule
Original & 3.138 & 3.901 \\
Hybrid / stale residuals & 3.834 & 3.228 \\
Hybrid / coherent residuals & 3.240 & 3.659 \\
\bottomrule
\end{tabular}
\endgroup

%% file: tables/downstream_uncertainty.tex
\begingroup\small
\renewcommand{\arraystretch}{1.12}
\setlength{\tabcolsep}{1.5pt}
\begin{tabular}{lrrrr}
\toprule
Task & Codec / ref. & Metric & $\Delta$ & 95\% CI \\
\midrule
Focus & Mimi / orig. & Clip & 6.77 & [4.55, 9.08] \\
Focus & Mimi / orig. & Pair & 6.19 & [3.69, 8.70] \\
Focus & Mimi / generic & Clip & 2.54 & [1.15, 4.07] \\
Focus & Mimi / generic & Pair & 1.51 & [0.78, 2.20] \\
Focus & ST / orig. & Clip & 13.82 & [11.70, 16.13] \\
Focus & ST / orig. & Pair & 5.46 & [3.26, 8.16] \\
Modality & Mimi / orig. & Clip & 2.53 & [-0.76, 5.79] \\
Modality & Mimi / orig. & Pair & 5.17 & [-0.61, 11.32] \\
Modality & Mimi / generic & Clip & 3.03 & [0.26, 5.73] \\
Modality & Mimi / generic & Pair & 4.62 & [-0.91, 10.42] \\
Modality & ST / orig. & Clip & 5.66 & [1.59, 9.60] \\
Modality & ST / orig. & Pair & 12.71 & [5.62, 20.06] \\
\bottomrule
\end{tabular}
\endgroup

%% file: references.bib
@misc{defossez2024moshi,
  title={Moshi: A Speech-Text Foundation Model for Real-Time Dialogue},
  author={D{\'e}fossez, Alexandre and Mazar{\'e}, Laurent and Orsini, Manu and Royer, Am{\'e}lie and P{\'e}rez, Patrick and J{\'e}gou, Herv{\'e} and Grave, Edouard and Zeghidour, Neil},
  year={2024}, eprint={2410.00037}, archivePrefix={arXiv},
  doi={10.48550/arXiv.2410.00037}, url={https://arxiv.org/abs/2410.00037}
}

@inproceedings{zhang2024speechtokenizer,
  title={{SpeechTokenizer}: Unified Speech Tokenizer for Speech Language Models},
  author={Zhang, Xin and Zhang, Dong and Li, Shimin and Zhou, Yaqian and Qiu, Xipeng},
  booktitle={The Twelfth International Conference on Learning Representations},
  year={2024}, url={https://proceedings.iclr.cc/paper_files/paper/2024/hash/86d1ab582afb247ccaa84bec4a7e24f7-Abstract-Conference.html}
}

@inproceedings{vigneaux2026probing,
  title={Probing Neural Audio Codecs for Distinctions among English Nuclear Tunes},
  author={Vigneaux, Juan Pablo and Cole, Jennifer},
  booktitle={Speech Prosody 2026}, year={2026},
  doi={10.21437/SpeechProsody.2026-5},
  url={https://www.isca-archive.org/speechprosody_2026/vigneaux26_speechprosody.html}
}

@inproceedings{sadok2025interpretability,
  title={Bringing Interpretability to Neural Audio Codecs},
  author={Sadok, Samir and Hauret, Julien and Bavu, {\'E}ric},
  booktitle={Interspeech 2025}, year={2025}, pages={5023--5027},
  doi={10.21437/Interspeech.2025-115},
  url={https://www.isca-archive.org/interspeech_2025/sadok25_interspeech.html}
}

@inproceedings{ye2023clapspeech,
  title={{CLAPSpeech}: Learning Prosody from Text Context with Contrastive Language-Audio Pre-Training},
  author={Ye, Zhenhui and Huang, Rongjie and Ren, Yi and Jiang, Ziyue and Liu, Jinglin and He, Jinzheng and Yin, Xiang and Zhao, Zhou},
  booktitle={Proceedings of the 61st Annual Meeting of the Association for Computational Linguistics (Volume 1: Long Papers)},
  year={2023}, pages={9317--9331}, publisher={Association for Computational Linguistics},
  doi={10.18653/v1/2023.acl-long.518}, url={https://aclanthology.org/2023.acl-long.518/}
}

@article{cole2023hierarchical,
  title={Hierarchical Distinctions in the Production and Perception of Nuclear Tunes in American English},
  author={Cole, Jennifer and Steffman, Jeremy and Shattuck-Hufnagel, Stefanie and Tilson, Sam},
  journal={Laboratory Phonology}, volume={14}, number={1}, year={2023},
  doi={10.16995/labphon.9437}, url={https://doi.org/10.16995/labphon.9437}
}

@inproceedings{liu2025inconsistency,
  title={Analyzing and Mitigating Inconsistency in Discrete Speech Tokens for Neural Codec Language Models},
  author={Liu, Wenrui and Guo, Zhifang and Xu, Jin and Lv, Yuanjun and Chu, Yunfei and Liu, Zemin and Lin, Junyang},
  booktitle={Proceedings of the 63rd Annual Meeting of the Association for Computational Linguistics (Volume 1: Long Papers)},
  year={2025}, pages={31035--31046}, publisher={Association for Computational Linguistics},
  doi={10.18653/v1/2025.acl-long.1498}, url={https://aclanthology.org/2025.acl-long.1498/}
}

@inproceedings{chi2025prosody,
  title={The Role of Prosody in Spoken Question Answering},
  author={Chi, Jie and de Seyssel, Maureen and Schluter, Natalie},
  booktitle={Findings of the Association for Computational Linguistics: NAACL 2025},
  year={2025}, pages={8483--8494}, publisher={Association for Computational Linguistics},
  doi={10.18653/v1/2025.findings-naacl.471}, url={https://aclanthology.org/2025.findings-naacl.471/}
}

@article{kachlicka2026english,
  title={English Prosody Dataset for Investigating English Prosody Acquisition},
  author={Kachlicka, Magdalena and Jasmin, Kyle and Symons, Ashley and Saito, Kazuya and Dick, Fred and Tierney, Adam},
  journal={Studies in Second Language Acquisition}, year={2026}, pages={1--20},
  doi={10.1017/S0272263126101788}, url={https://doi.org/10.1017/S0272263126101788}
}

@misc{grabe2002ivie,
  title={Intonational Variation in English: The {IViE} Corpus Documentation},
  author={Grabe, Esther}, year={2002},
  url={https://www.phon.ox.ac.uk/files/apps/old_IViE/documentation.html},
  note={Corpus documentation, June 28, 2002}
}

@article{chen2022wavlm,
  title={{WavLM}: Large-Scale Self-Supervised Pre-Training for Full Stack Speech Processing},
  author={Chen, Sanyuan and Wang, Chengyi and Chen, Zhengyang and Wu, Yu and Liu, Shujie and Chen, Zhuo and Li, Jinyu and Kanda, Naoyuki and Yoshioka, Takuya and Xiao, Xiong and Wu, Jian and Zhou, Long and Ren, Shuo and Qian, Yanmin and Qian, Yao and Wu, Jian and Zeng, Michael and Yu, Xiangzhan and Wei, Furu},
  journal={IEEE Journal of Selected Topics in Signal Processing}, year={2022},
  doi={10.1109/JSTSP.2022.3188113}, url={https://doi.org/10.1109/JSTSP.2022.3188113}
}

@inproceedings{houlsby2019parameter,
  title={Parameter-Efficient Transfer Learning for {NLP}},
  author={Houlsby, Neil and Giurgiu, Andrei and Jastrzebski, Stanislaw and Morrone, Bruna and de Laroussilhe, Quentin and Gesmundo, Andrea and Attariyan, Mona and Gelly, Sylvain},
  booktitle={Proceedings of the 36th International Conference on Machine Learning},
  year={2019}, volume={97}, pages={2790--2799}, series={Proceedings of Machine Learning Research},
  url={https://proceedings.mlr.press/v97/houlsby19a.html}
}

@inproceedings{schroff2015facenet,
  title={{FaceNet}: A Unified Embedding for Face Recognition and Clustering},
  author={Schroff, Florian and Kalenichenko, Dmitry and Philbin, James},
  booktitle={Proceedings of the IEEE Conference on Computer Vision and Pattern Recognition},
  year={2015}, pages={815--823},
  url={https://openaccess.thecvf.com/content_cvpr_2015/html/Schroff_FaceNet_A_Unified_2015_CVPR_paper.html}
}

@inproceedings{panayotov2015librispeech,
  title={{LibriSpeech}: An {ASR} Corpus Based on Public Domain Audio Books},
  author={Panayotov, Vassil and Chen, Guoguo and Povey, Daniel and Khudanpur, Sanjeev},
  booktitle={2015 IEEE International Conference on Acoustics, Speech and Signal Processing},
  year={2015}, pages={5206--5210}, doi={10.1109/ICASSP.2015.7178964},
  url={https://www.openslr.org/12}
}

@inproceedings{radford2023whisper,
  title={Robust Speech Recognition via Large-Scale Weak Supervision},
  author={Radford, Alec and Kim, Jong Wook and Xu, Tao and Brockman, Greg and McLeavey, Christine and Sutskever, Ilya},
  booktitle={Proceedings of the 40th International Conference on Machine Learning},
  year={2023}, volume={202}, pages={28492--28518}, series={Proceedings of Machine Learning Research},
  url={https://proceedings.mlr.press/v202/radford23a.html}
}

@inproceedings{saeki2022utmos,
  title={{UTMOS}: {UTokyo-SaruLab} System for {VoiceMOS} Challenge 2022},
  author={Saeki, Takaaki and Xin, Detai and Nakata, Wataru and Koriyama, Tomoki and Takamichi, Shinnosuke and Saruwatari, Hiroshi},
  booktitle={Interspeech 2022}, year={2022}, pages={4521--4525},
  doi={10.21437/Interspeech.2022-439},
  url={https://www.isca-archive.org/interspeech_2022/saeki22c_interspeech.html}
}
